\documentclass[11pt,preprint,amsmath,aps,nofootinbib,amssymb,superscriptaddress]{revtex4}
\usepackage{graphicx}% Include figure files
\usepackage[english]{babel}
\usepackage{bm}% bold math
\usepackage{ragged2e}
\usepackage[font=small,labelfont=bf,justification=raggedright]{caption}
\usepackage[utf8]{inputenc}
\usepackage[tikz]{bclogo}
\usepackage[framemethod=tikz]{mdframed}

\usepackage{color}
\newsavebox{\measurebox}
\begin{document}
% Use the class-defined line spacing for consistent 11pt typography.
\title{Classical exact solutions for a FRW  in chiral like cosmology with power law potentials.}
\author{J. Socorro}
\email{socorro@fisica.ugto.mx}
 \affiliation{Departamento de
F\'{\i}sica, DCeI, Universidad de Guanajuato-Campus Le\'on, C.P.
37150, Le\'on, Guanajuato, M\'exico}

\author{A. Gil-Ocaranza}
\email{victor.gil@academicos.udg.mx} \affiliation{Departamento de Física, Centro de Investigación y de Estudios Avanzados del Instituto
Politécnico Nacional
Apartado Postal 14-740, 07000, Ciudad de México, México.}
\affiliation{Universidad de Guadalajara, Centro Universitario de la Costa, Departamento de Ciencias Exactas e Ingenierías, Av. Universidad de Guadalajara 203, Ixtapa, Los Tamarindos, 48280 Puerto Vallarta, Jal.,México.}
\author{Juan Luis P\'erez $^1$ }
\email{jl.perezp@ugto.mx}
\begin{abstract}
We investigate a spatially flat Friedmann--Robertson--Walker cosmological model with two scalar fields, mixed kinetic coupling, and power-law potentials. Within the Hamiltonian formalism, canonical transformations allow us to obtain exact classical solutions for different kinetic configurations. The equivalence between positive and negative potential powers is established through a field redefinition, and the admissibility conditions of the solutions are discussed. The cosmological evolution is analyzed in proper cosmic time, including the asymptotic behavior, energy conditions, and singularities of representative solutions. Different regimes of accelerated and decelerated expansion are obtained, together with a regular background bounce in a particular phantom configuration. The physical implications and limitations associated with negative kinetic eigenvalues are also discussed.
\end{abstract}

\maketitle

\section{Introduction}
{
Scalar-field models provide a useful framework for investigating the dynamics of the Universe, particularly in the context of inflation and late-time cosmic acceleration \cite{bassett,copeland1,Tsujikawa2013}. Models involving multiple scalar fields extend this framework by allowing interactions between different degrees of freedom and a richer kinetic structure. In particular, systems with canonical and phantom kinetic modes have been investigated in the context of quintom cosmology \cite{Cai2009}.

An important class of multifield theories is described by chiral cosmological models, in which the kinetic sector is characterized by a metric on the scalar-field space \cite{chervon1995,Chervon2013,Chervon2019}. The off-diagonal components of this metric introduce kinetic couplings between the fields. Such couplings affect the kinetic eigenmodes and the structure of the cosmological equations. Exact solutions and the dynamical properties of related multifield models have been investigated using several analytical approaches \cite{Paliathanasis2019,Paliathanasis2020a,Paliathanasis2020b,Dimakis:2019qfs,Paliathanasis:2014yfa}.

Early work on assisted inflation established the relevance of multiple scalar fields with exponential potentials \cite{Liddle1998,Copeland1999}. Mixed kinetic terms have also been investigated in quintom cosmology \cite{SaridakisWeller2010}. Curved field spaces provide a distinct setting for multifield dynamics, including hyperbolic inflation and its extensions \cite{Brown2018,PaliathanasisLeon2022,ChenSoda2021,Giacomini2021}. Exact solutions have also been derived using superpotential methods \cite{Russo2023}.

Recent studies have also examined integrable two-field chiral models, qualitative dynamics, and anisotropic exact solutions \cite{IvanovVernov2024,ZhuravlevChervon2020,Paliathanasis2021}.

In the present work, we consider a spatially flat Friedmann--Robertson--Walker (FRW) universe sourced by two scalar fields with a field-dependent kinetic matrix and a separable power-law potential. The particular form of the kinetic matrix permits a logarithmic redefinition of the scalar fields, which renders the kinetic matrix constant (and the nondegenerate field-space geometry flat) and transforms the power-law potentials into exponential potentials. Within the Hamiltonian formalism, suitable canonical transformations and an algebraic restriction on the mixed kinetic coupling allow the equations for the potential-dependent variables to be decoupled. This restriction gives rise to two algebraic branches, whose properties depend on the parameters of the model.

Related power-law scalar-field models have previously been considered in anisotropic Bianchi type I geometries \cite{arXiv:2604.10878}. Here, we focus on the isotropic FRW setting and examine both positive and negative powers within the same framework. Our aim is to obtain classical exact solutions and examine the role of the two coupling branches for different choices of the diagonal kinetic coefficients. The conventional quintessence-like, phantom-like, and quintom-like labels refer initially to these diagonal choices; the kinetic character of the coupled system must be determined from the full kinetic matrix.

The paper is organized as follows. Section~\ref{model} introduces the cosmological model, the field equations, and the Hamiltonian formulation. Section~\ref{negative} describes the canonical reduction for both signs of the potential powers. Section~\ref{structure} presents the exact solutions, followed by their cosmological observables. Finally, Section~\ref{conclusions} summarizes the main results.
}

\section{Model}\label{model}
{
We consider a spatially flat FRW universe with two scalar fields and a separable power-law potential. We write the action density as
\begin{equation}
\mathcal L=\sqrt{-g}\left[R-\frac12 K^{ab}(\phi_i)g^{\mu\nu}\nabla_\mu\phi_a\nabla_\nu\phi_b-V(\phi_1,\phi_2)\right].\label{lagra}
\end{equation}
Here $V=V_1\phi_1^{s\lambda_1}+V_2\phi_2^{s\lambda_2}$, with $s=\pm1$, $\lambda_2>\lambda_1>0$, and $\phi_i>0$. The symmetric kinetic matrix is
\begin{equation}
K^{ab}(\phi_i)=\begin{pmatrix}
m^{11}/\phi_1^2 & m^{12}/(\phi_1\phi_2)\\
m^{12}/(\phi_1\phi_2)&m^{22}/\phi_2^2
\end{pmatrix}.
\end{equation}
The coefficients $m^{ab}$ are constants. The labels quintessence-like, phantom-like, and quintom-like refer to the diagonal choices $(+1,+1)$, $(-1,-1)$, and $(+1,-1)$, respectively. The actual kinetic signature is determined by the full matrix.

Direct variation of the action gives
\begin{align}
G_{\alpha\beta}&=\frac12 K^{ab}\left(\nabla_\alpha\phi_a\nabla_\beta\phi_b-\frac12g_{\alpha\beta}\nabla_\mu\phi_a\nabla^\mu\phi_b\right)-\frac12g_{\alpha\beta}V,\label{mono}\\
0&=K^{cb}\Box\phi_b+\left(\frac{\partial K^{cb}}{\partial\phi_a}-\frac12\frac{\partial K^{ab}}{\partial\phi_c}\right)\nabla_\mu\phi_a\nabla^\mu\phi_b-\frac{\partial V}{\partial\phi_c}.\label{ekg-phi}
\end{align}
Here repeated field indices are summed. We use signature $(-,+,+,+)$ and the curvature convention $R^\rho{}_{\sigma\mu\nu}=\partial_\mu\Gamma^\rho_{\nu\sigma}-\partial_\nu\Gamma^\rho_{\mu\sigma}+\Gamma^\rho_{\mu\lambda}\Gamma^\lambda_{\nu\sigma}-\Gamma^\rho_{\nu\lambda}\Gamma^\lambda_{\mu\sigma}$, with $R_{\sigma\nu}=R^\rho{}_{\sigma\rho\nu}$.

The line element for the spatially flat two-field FRW model is
\begin{equation}
\rm ds^2=-N(t)^2 dt^2 +e^{2\Omega(t)} \left[dr^2
+r^2(d\theta^2+\sin^2\theta d\phi^2) \right], \label{frw}
\end{equation}
where $N(t)$ is the lapse function, $A(t)=e^{\Omega(t)}$ is the scale factor in Misner parametrization, and $\Omega\in\mathbb R$.

After discarding the gravitational boundary term and dividing by the fiducial comoving volume, we use the negative of the reduced action density in Eq.~(\ref{lagra}). This overall sign leaves the classical equations unchanged and fixes the convention for the canonical momenta used below. The resulting reduced Lagrangian is
\begin{equation}\label{lagrafrw}
\rm {\cal{L}}= \rm
e^{3\Omega}\left(\frac{6\dot{\Omega}^2}{N}-\frac{m^{11}\dot{\phi_1}^2}{2N
\phi_1^2}-\frac{m^{22}\dot{\phi_2}^2}{2N\phi_2^2}
-\frac{m^{12}\dot{\phi_1} \dot \phi_2}{N\phi_1 \phi_2}+ N V_1
\phi_1^{\pm \lambda_1} +N V_2 \phi_2^{\pm \lambda_2} \right),
\end{equation}

Under the transformation $\phi_i=e^{\varphi_i}$, we have $\dot\phi_i/\phi_i=\dot\varphi_i$. The reduced Lagrangian becomes
\begin{equation}
\rm {\cal{L}}= \rm
e^{3\Omega}\left(\frac{6\dot{\Omega}^2}{N}-\frac{m^{11}\dot{\varphi_1}^2}{2N
}-\frac{m^{22}\dot{\varphi_2}^2}{2N} -\frac{m^{12}\dot{\varphi_1}
\dot {\varphi_2}}{N}+ N V_1 e^{\pm \lambda_1\varphi_1} +N V_2 e^{\pm
\lambda_2 \varphi_2} \right),
\end{equation}

where an overdot denotes a derivative with respect to coordinate time. The momenta conjugate to $q^\mu=(\Omega,\varphi_1,\varphi_2)$ and the corresponding velocities are
\begin{equation}\label{mom_conjugados_26}
\begin{split}
\rm \Pi_\Omega &= \rm 12 \frac{e^{3\Omega}}{N}\dot \Omega,\\
\rm \Pi_{\varphi_1}&=\rm  -\frac{e^{3\Omega}}{N}\left( m^{11}\dot\varphi_1 +m^{12} \dot \varphi_2\right),\\
\rm \Pi_{\varphi_2}&=\rm -\frac{e^{3\Omega}}{N}\left(
m^{12}\dot\varphi_1 +m^{22} \dot \varphi_2\right),
\end{split}
\qquad
\begin{split}
\rm \dot \Omega&=\rm \frac{N e^{-3\Omega}}{12} \Pi_\Omega,\\
\rm \dot \varphi_1&=\rm N \frac{e^{-3\Omega}}{\Delta}\left(-m^{22} \Pi_{\varphi_1}+m^{12} \Pi_{\varphi_2} \right),\\
\rm \dot \varphi_2&=\rm N\frac{e^{-3\Omega}}{\Delta}\left(m^{12}
\Pi_{\varphi_1}- m^{11}\Pi_{\varphi_2} \right),
\end{split}
\end{equation}

where $\Delta =m^{11}m^{22}-\left(m^{12}\right)^2$.
Writing Eq.~(\ref{lagrafrw}) in canonical form, $\mathcal L_{\rm can}=\Pi_q\dot q-N\mathcal H$, variation with respect to the lapse gives the constraint $\mathcal H=0$. The Hamiltonian density is
\begin{equation}
\rm {\cal H}= \frac{e^{-3\Omega}}{24} \left[ \Pi_\Omega^2-\frac{12
m^{22}}{\Delta} \Pi_{\varphi_1}^2-\frac{12
m^{11}}{\Delta}\Pi_{\varphi_2}^2+\frac{24 m^{12}}{\Delta}
\Pi_{\varphi_1}\Pi_{\varphi_2} -24V_1 e^{\pm \lambda_1
\varphi_1+6\Omega} -24V_2 e^{\pm \lambda_2\varphi_2+6\Omega}\right]
\,. \label{hamifrw}
\end{equation}
The determinant $\Delta$ must be nonzero for the Legendre transformation. The eigenvalues of the constant kinetic matrix are
\begin{equation}
\kappa_\pm=\frac{m^{11}+m^{22}\pm\sqrt{(m^{11}-m^{22})^2+4(m^{12})^2}}{2}.
\end{equation}
The signs of these eigenvalues, rather than the diagonal entries alone, determine the kinetic signature. Although the constant kinetic matrix can be diagonalized by a linear field transformation, the potential generally becomes nonseparable in the resulting basis. The logarithmic variables are therefore convenient for the canonical reduction.

\subsection{Equivalence of positive and negative potential powers}
On the domain $\phi_i>0$, the logarithmic map is invertible. Let $\boldsymbol\varphi=(\varphi_1,\varphi_2)^T$ and $V_s=\sum_{i=1}^2 V_i e^{s\lambda_i\varphi_i}$. Consider the simultaneous transformation
\begin{equation}
(s,\boldsymbol\varphi,g_{\mu\nu})\mapsto(-s,-\boldsymbol\varphi,g_{\mu\nu}).
\end{equation}
The potential satisfies $V_{-s}(-\boldsymbol\varphi)=V_s(\boldsymbol\varphi)$, while the kinetic contraction obeys
\begin{equation}
 g^{\mu\nu}\partial_\mu(-\boldsymbol\varphi)^T M\partial_\nu(-\boldsymbol\varphi)
 =g^{\mu\nu}\partial_\mu\boldsymbol\varphi^T M\partial_\nu\boldsymbol\varphi.
\end{equation}
In particular, both derivatives in the mixed kinetic term change sign, leaving their product unchanged. The gravitational term is unaffected. Consequently, the actions satisfy $S_{-s}[g,-\boldsymbol\varphi]=S_s[g,\boldsymbol\varphi]$. This is an equivalence by field redefinition, not a symmetry of the potential at fixed $s$. In the original variables it corresponds to $\phi_i\mapsto1/\phi_i$ (in the field units used here).

The map is also canonical: $\Pi_{\varphi_i}\mapsto-\Pi_{\varphi_i}$, while $\Omega$ and $\Pi_\Omega$ remain unchanged. Thus the canonical one-form and Hamiltonian constraint are preserved. At a common initial cosmic time, the mapped data satisfy
\begin{align}
\varphi_i^{(-s)}&=-\varphi_i^{(s)},& v_i^{(-s)}&=-v_i^{(s)},\\
 A^{(-s)}&=A^{(s)},& H^{(-s)}&=H^{(s)}.
\end{align}
For these data the stress tensor is identical, and hence the metric evolution, $K$, $V$, $\rho$, $p$, $H$, $q$, $w_{\rm eff}$ and curvature coincide wherever defined. The individual scalar profiles are reflected rather than identical. The eigenvalues of $M$ are unchanged, so the map does not remove ghost modes or alter the kinetic classification. In particular, it does not interchange the two roots $m_\pm$ of the mixed coupling.

This equivalence holds for the specified action and mapped initial data, not for arbitrary identical numerical field initial conditions. Additional interactions that are not transformed consistently, or a different field domain, need not preserve it. Reflecting only one field at fixed nonzero $m^{12}$ would change the mixed kinetic term. Accordingly, we present one representative for each kinetic branch rather than counting the two common potential signs as distinct background cosmologies.
}

\section{Canonical reduction}\label{negative}\label{positive}
{
Let $s=\pm1$ denote the sign of the potential powers. In the gauge $N=24e^{3\Omega}$, define $\boldsymbol\xi=T_s(\Omega,\varphi_1,\varphi_2)^T$, where
\begin{equation}
T_s=\begin{pmatrix}-6&-s\lambda_1&0\\-6&0&-s\lambda_2\\-4&\lambda_1/6&\lambda_2/6\end{pmatrix}.
\end{equation}
The momenta transform as $\boldsymbol\Pi=T_s^T\mathbf P$. With $G=\operatorname{diag}(1,-12M^{-1})$, where $M=(m^{ab})$, the transformed kinetic matrix is $T_sGT_s^T$. The coefficient of $P_1P_2$ vanishes if $3\Delta=-\lambda_1\lambda_2m^{12}$. Writing $L=\lambda_1\lambda_2$, this gives
\begin{equation}\label{m12}
m^{12}_\pm=\frac{L}{6}\left(1\pm\sqrt{1+36m^{11}m^{22}/L^2}\right).
\end{equation}
For opposite diagonal signs the roots are real for $L\ge6$ and coincide at equality. For equal diagonal signs the plus root gives $\Delta<0$ and the minus root gives $\Delta>0$.
\begin{table}[ht]
\caption{Kinetic signatures and representative solution families for $\lambda_1=2$, $\lambda_2=4$, and $V_i>0$. The constraint must additionally be imposed.}\label{scheme}
\begin{tabular}{ccccc}\hline
Diagonal sector & Root & Signature & $F_1$ & $F_2$\\\hline
Quintessence & $+$ & $(+,-)$ & $\sinh$ & $\sinh$\\
Quintessence & $-$ & $(+,+)$ & $\cosh$ & $\cosh$\\
Phantom & $+$ & $(+,-)$ & $\sinh$ & $\sinh$\\
Phantom & $-$ & $(-,-)$ & $\sin$ & $\sin$\\
Quintom & $+$ & $(+,-)$ & $\sinh$ & $\sinh$\\
Quintom & $-$ & $(+,-)$ & $\cosh$ & $\sinh$\\\hline
\end{tabular}
\end{table}
Define $X_1=\lambda_1^2m^{22}/\Delta$ and $X_2=\lambda_2^2m^{11}/\Delta$. Both charts give
\begin{align}
\mathcal H&=\sum_i(Q_iP_i^2+D_iP_iP_3-24V_i e^{-\xi_i})+CP_3^2,\\
Q_i&=36-12X_i,\quad C=14-(X_1+X_2)/3,\\
D_i&=48+12s+4sX_i.
\end{align}
The kinetic signatures are summarized in Table~\ref{scheme}.
}
\section{Exact classical solutions}\label{structure}
{
Hamilton's equations for the canonical variables yield
\begin{align}
\dot{\xi}_i &= 2Q_iP_i+D_iP_3,\\
\dot{P}_i &= -24V_i e^{-\xi_i},\\
\dot{P}_3 &= 0,
\end{align}
where $i=1,2$. Consequently, $P_3=p_3$ is a constant
of motion. Taking the time derivative of $\dot{\xi}_i$
and using the corresponding Hamilton equation for
$P_i$, we obtain
\begin{equation}
\ddot{\xi}_i=-48Q_iV_i e^{-\xi_i}.
\end{equation}
Multiplying this equation by $2\dot{\xi}_i$ and
integrating, we find
\begin{equation}
E_i=\dot{\xi}_i^2-96Q_iV_i e^{-\xi_i},
\end{equation}
where $E_i$ are integration constants.

To express the Hamiltonian constraint in terms of the
velocities, we solve for the canonical momenta,
\begin{equation}
P_i=\frac{\dot{\xi}_i-D_ip_3}{2Q_i}.
\end{equation}
This step requires $Q_1Q_2\ne0$. Hence, the following
derivation is restricted to the nondegenerate cases.

Substituting these expressions into the Hamiltonian
constraint, we obtain
\begin{align}
{\cal H}={}&
\sum_{i=1}^{2}
\frac{\dot{\xi}_i^2-96Q_iV_i e^{-\xi_i}}{4Q_i}
\nonumber\\
&+\left(C-\sum_{i=1}^{2}
\frac{D_i^2}{4Q_i}\right)p_3^2=0.
\end{align}
Introducing the coefficient
\begin{equation}
B=C-\sum_{i=1}^{2}\frac{D_i^2}{4Q_i},
\end{equation}
the Hamiltonian constraint reduces to
\begin{equation}
\sum_{i=1}^{2}\frac{E_i}{4Q_i}+Bp_3^2=0.
\end{equation}
The degenerate cases with $Q_i=0$ require a separate
integration and are not considered here.
For $V_i>0$ and $r_i>0$, the solutions can be written as
\begin{align}
z_i&=r_it-q_i,\quad \xi_i=\ln(24|Q_iV_i|/r_i^2)+2\ln|F_i(z_i)|,\\
P_i&=(\dot\xi_i-D_ip_3)/(2Q_i),\\
\xi_3&=\beta_3+2Bp_3(t-t_*)+\sum_i(D_i/Q_i)\ln|F_i(z_i)|.
\end{align}
The admissible choices are $F_i=\sinh z_i$ for $Q_i>0,E_i=4r_i^2$; $\cosh z_i$ for $Q_i<0,E_i=4r_i^2$; $\sin z_i$ for $Q_i>0,E_i=-4r_i^2$. For $E_i=0$ and $Q_i>0$, the corresponding solution is $\xi_i=\ln(24Q_iV_i)+2\ln|t-t_i|$; in the expression for $\xi_3$, replace $\ln|F_i|$ by $\ln|t-t_i|$ for that mode, absorbing constants into $\beta_3$. Each solution is restricted to a connected interval excluding zeros of $F_i$. For $B\ne0$, reality requires $-\sum_i E_i/(4Q_iB)\ge0$. If $B=0$, the sum must vanish. The exceptional cases $Q_i=0$ are outside the families considered here; we do not claim an exhaustive classification.

For the phantom minus root the kinetic matrix is negative definite, hence $Q_i>0$ and $B>0$. Two hyperbolic-sine solutions cannot satisfy the constraint with real $p_3$. Two trigonometric solutions instead give $p_3^2=\sum_i r_i^2/(BQ_i)>0$.

For the six representative branches, the constraint also fixes
$p_3^2$ once the solution type and the constants $r_i$ have been
chosen; it is not an additional independent fitting parameter.
Using $r_1=1$, $r_2=2$, the corresponding values are reported
in Table~\ref{tab:branch_invariants}. Direct numerical
substitution of the analytical expressions at an interior point
$t=0.35$ yields absolute residuals below $8\times10^{-15}$
for both the decoupled equations and the reduced Hamiltonian
constraint in all six branches (double precision). These
checks support the internal consistency of the displayed
canonical solutions; they do not replace an independent
verification of all figure-generation steps or a proof of
global regularity.

The original variables are recovered without further integration from $(\Omega,\varphi_1,\varphi_2)^T=T_s^{-1}\boldsymbol\xi$, $A=e^\Omega$, and $\phi_i=e^{\varphi_i}$. Under simultaneous field reflection the metric is unchanged and $\phi_i^{(+)}\phi_i^{(-)}=1$ for mapped initial data.
}
\section{Cosmological observables}
\begin{figure*}[p]\centering
\includegraphics[width=.98\textwidth,height=.87\textheight,keepaspectratio]{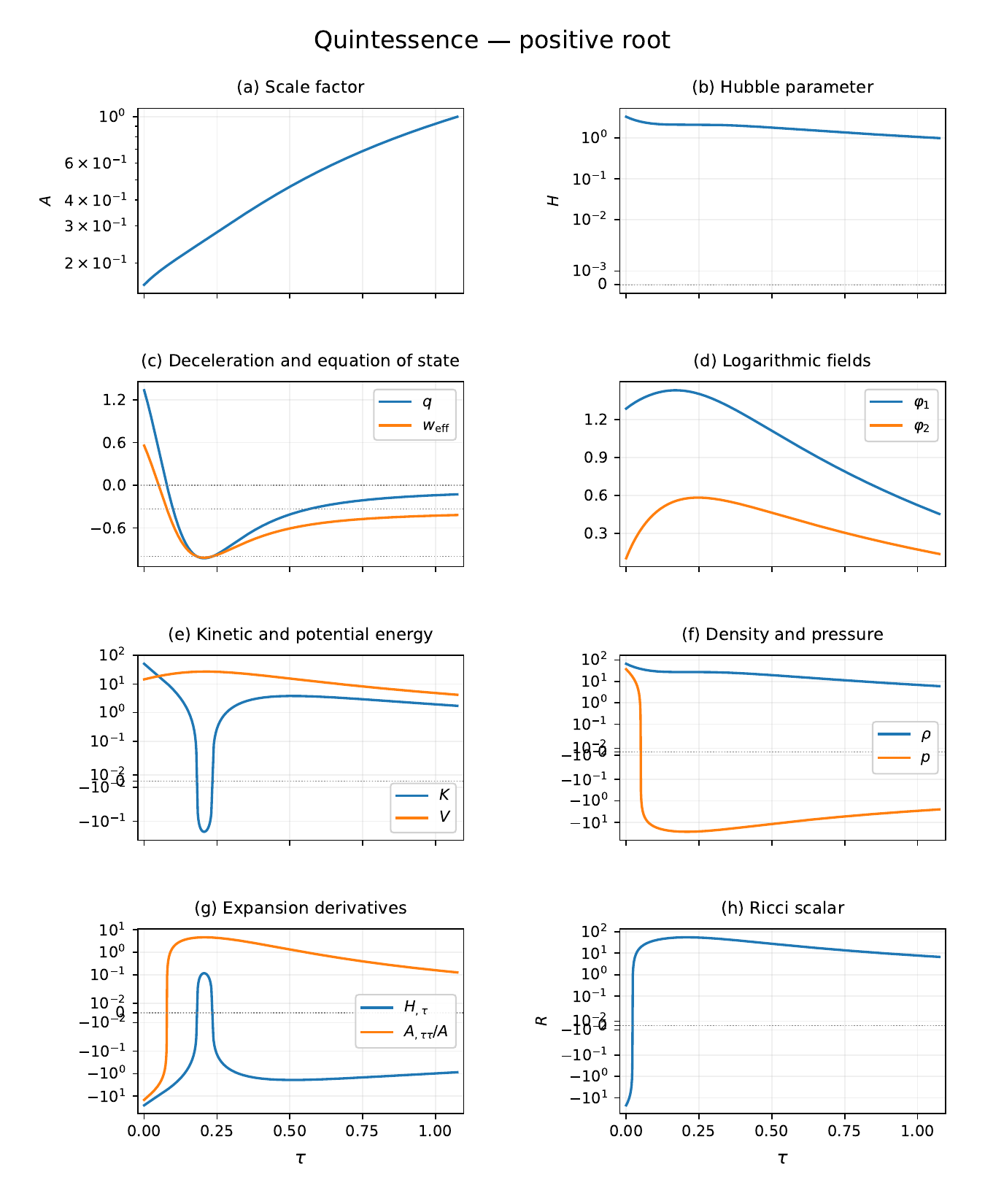}
\caption{Quintessence plus branch. Illustrative units, without present-day $H_0$ calibration; independent cosmic-time and vertical scales; the scale factor uses a logarithmic axis, and signed quantities with a large dynamic range use symmetric logarithmic axes. The dashed vertical line, when present, marks the sampled bounce location. Values of $q$ and $w_{\rm eff}$ are interrupted around $H=0$.}\label{fig:quintessence_plus}
\end{figure*}

\begin{figure*}[p]\centering
\includegraphics[width=.98\textwidth,height=.87\textheight,keepaspectratio]{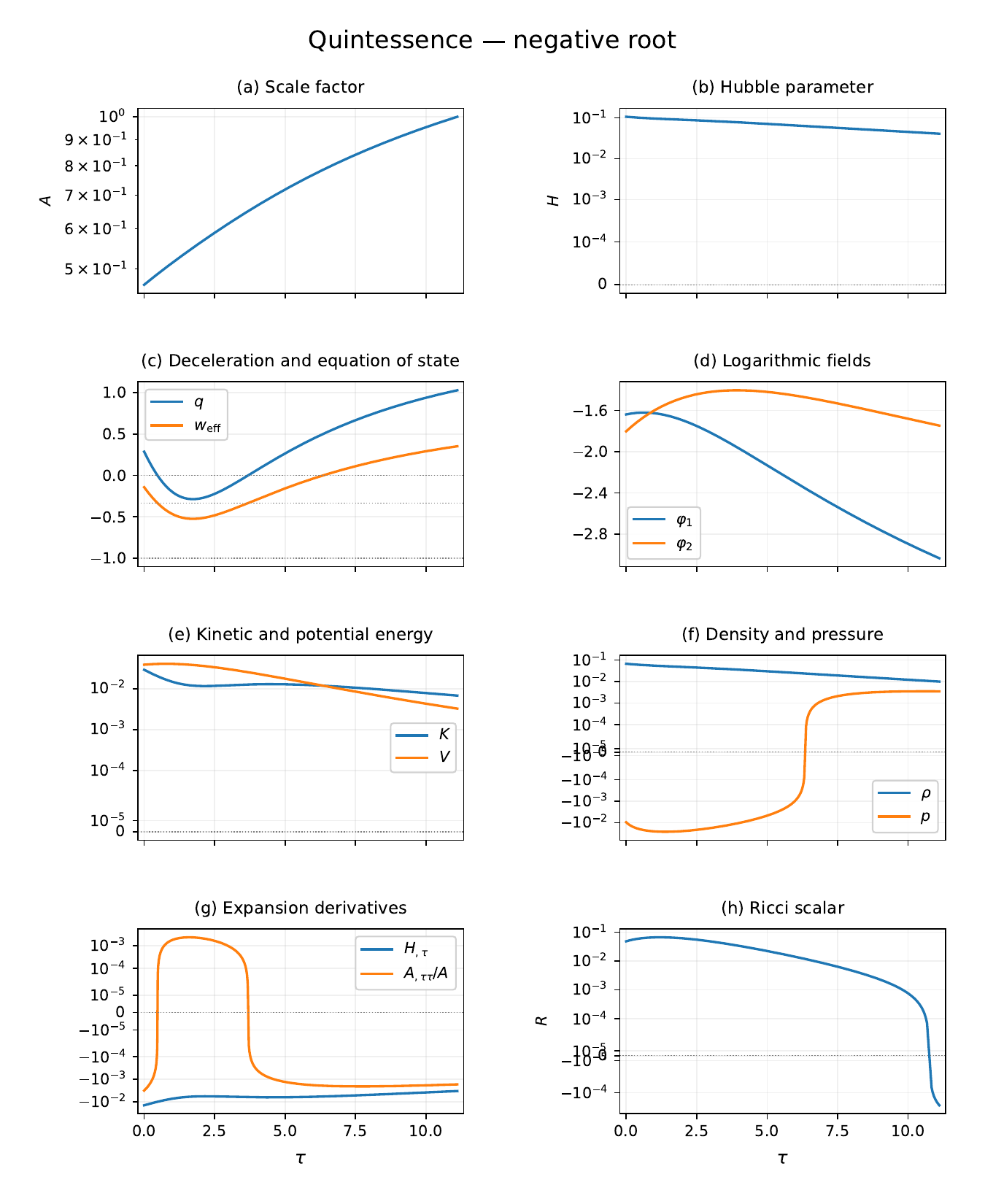}
\caption{Quintessence minus branch. Illustrative units, without present-day $H_0$ calibration; independent cosmic-time and vertical scales; the scale factor uses a logarithmic axis, and signed quantities with a large dynamic range use symmetric logarithmic axes. The dashed vertical line, when present, marks the sampled bounce location. Values of $q$ and $w_{\rm eff}$ are interrupted around $H=0$.}\label{fig:quintessence_minus}
\end{figure*}

\begin{figure*}[p]\centering
\includegraphics[width=.98\textwidth,height=.87\textheight,keepaspectratio]{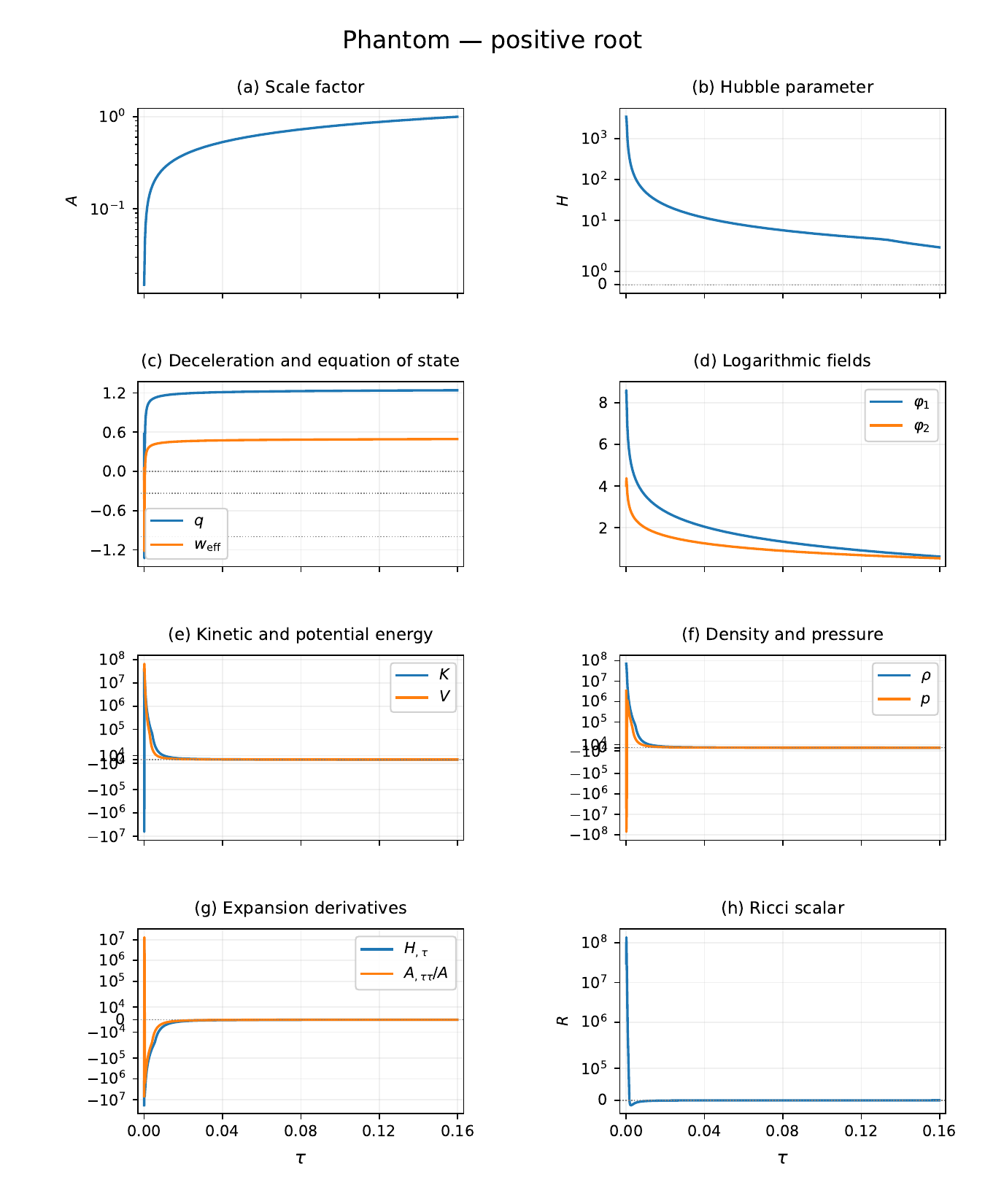}
\caption{Phantom plus branch. Illustrative units, without present-day $H_0$ calibration; independent cosmic-time and vertical scales; the scale factor uses a logarithmic axis, and signed quantities with a large dynamic range use symmetric logarithmic axes. The dashed vertical line, when present, marks the sampled bounce location. Values of $q$ and $w_{\rm eff}$ are interrupted around $H=0$.}\label{fig:phantom_plus}
\end{figure*}

\begin{figure*}[p]\centering
\includegraphics[width=.98\textwidth,height=.87\textheight,keepaspectratio]{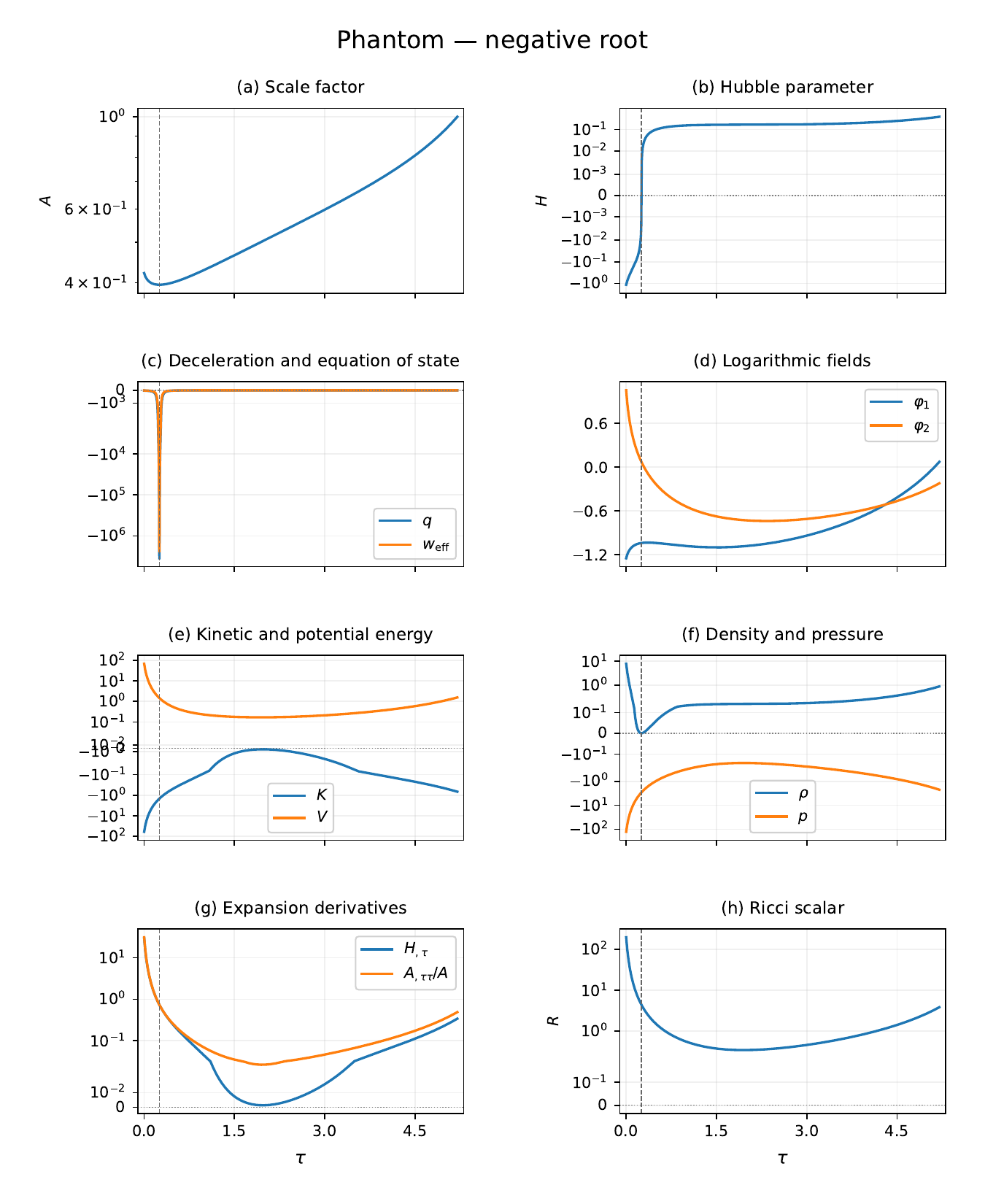}
\caption{Phantom minus branch. Illustrative units, without present-day $H_0$ calibration; independent cosmic-time and vertical scales; the scale factor uses a logarithmic axis, and signed quantities with a large dynamic range use symmetric logarithmic axes. The dashed vertical line, when present, marks the sampled bounce location. Values of $q$ and $w_{\rm eff}$ are interrupted around $H=0$.}\label{fig:phantom_minus}
\end{figure*}

\begin{figure*}[p]\centering
\includegraphics[width=.98\textwidth,height=.87\textheight,keepaspectratio]{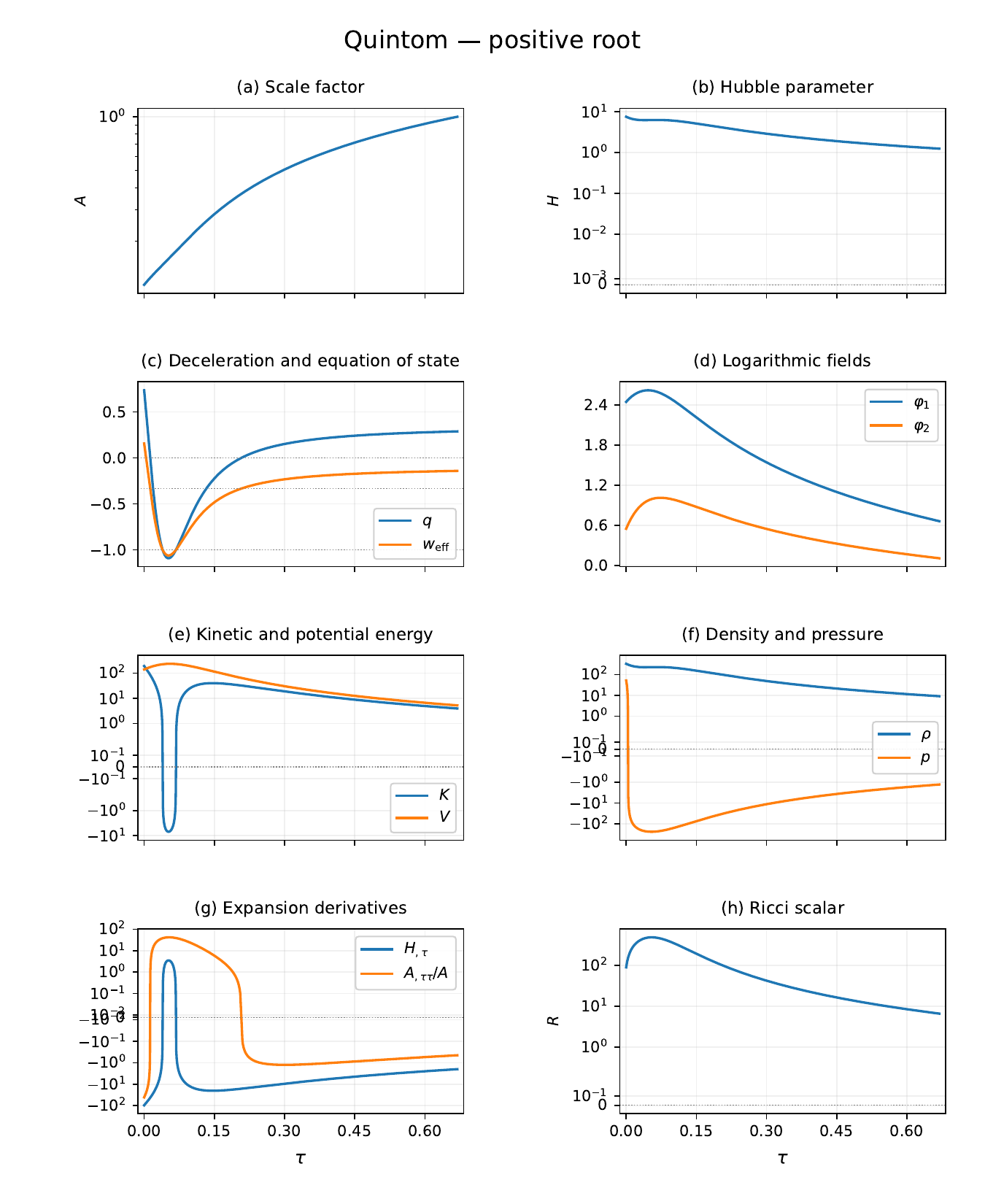}
\caption{Quintom plus branch. Illustrative units, without present-day $H_0$ calibration; independent cosmic-time and vertical scales; the scale factor uses a logarithmic axis, and signed quantities with a large dynamic range use symmetric logarithmic axes. The dashed vertical line, when present, marks the sampled bounce location. Values of $q$ and $w_{\rm eff}$ are interrupted around $H=0$.}\label{fig:quintom_plus}
\end{figure*}

\begin{figure*}[p]\centering
\includegraphics[width=.98\textwidth,height=.87\textheight,keepaspectratio]{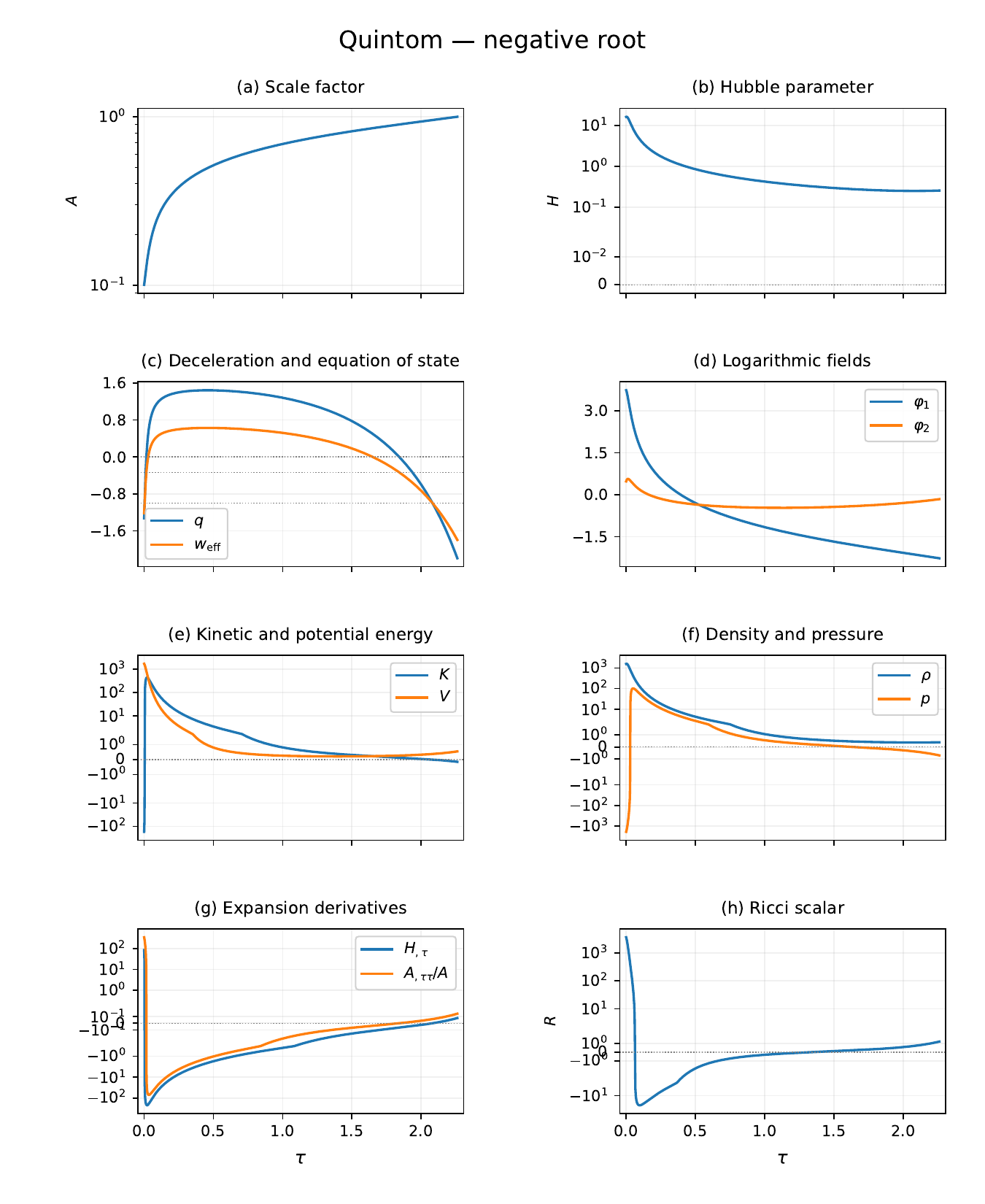}
\caption{Quintom minus branch. Illustrative units, without present-day $H_0$ calibration; independent cosmic-time and vertical scales; the scale factor uses a logarithmic axis, and signed quantities with a large dynamic range use symmetric logarithmic axes. The dashed vertical line, when present, marks the sampled bounce location. Values of $q$ and $w_{\rm eff}$ are interrupted around $H=0$.}\label{fig:quintom_minus}
\end{figure*}

{
The proper cosmic time satisfies $d\tau=24e^{3\Omega}dt$. The Hubble parameter, deceleration parameter, and effective equation of state are
\begin{align}
H&=\frac{\dot\Omega}{24e^{3\Omega}},\\
q&=2-\frac{\ddot\Omega}{\dot\Omega^2},\qquad
w_{\rm eff}=\frac{2q-1}{3}.
\end{align}
The last two expressions are defined only where $H\ne0$. A regular bounce requires $\dot\Omega=0$ and $\ddot\Omega>0$. Exponential growth in the coordinate time does not by itself imply de Sitter expansion: if $A\sim A_0e^{kt}$ with $k>0$, then $A\propto\tau^{1/3}$ asymptotically.
For illustration, we choose $\lambda_1=2$, $\lambda_2=4$, $V_1=V_2=1$, $r_1=1$, $r_2=2$, and $q_1=q_2=0$. The scale factor is rescaled to $A(t_{\rm ref})=1$ at the coordinate-time sample $t_{\rm ref}=0.02$ before time reversal. This fixes an arbitrary multiplicative normalization of $A$, not an observational present-day epoch: neither $t_{\rm ref}$ nor the origin of the plotted cosmic time is identified with $z=0$. The plotted $H$ is the dimensional Hubble rate in the model's chosen units, not $E=H/H_0$; in particular, a plotted value $H=1$ does not imply the present-day Hubble rate. If a reference Hubble rate is desired on an expanding segment, one may define $H_{\rm ref}=H(\tau_{\rm ref})>0$ and $E(\tau)=H(\tau)/H_{\rm ref}$, so $E(\tau_{\rm ref})=1$ by construction. Calling $H_{\rm ref}$ the measured $H_0$ would require an independent observational calibration. We select the positive root of $p_3$ before time reversal and sample $0.02\le t\le1.55$ at 5000 uniformly spaced points. We reverse the complete solution and shift the cosmic-time origin to the other endpoint of the sampled interval. These choices are illustrative rather than observational constraints.
To characterize the background further, let $v_i=d\varphi_i/d\tau$ and define the scalar kinetic and potential contributions by
\begin{align}
K&=\tfrac12\mathbf v^{\rm T}M\mathbf v,\qquad V=\sum_{i=1}^2 V_i e^{s\lambda_i\varphi_i},\\
\rho&=K+V,\qquad p=K-V.
\end{align}
In our normalization, $\rho=6H^2$ and $H_{,\tau}=-K/2$. The acceleration and Ricci scalar (with the convention $R=6(H_{,\tau}+2H^2)$) are
\begin{align}
\frac{A_{,\tau\tau}}{A}&=H_{,\tau}+H^2,\\
R&=6(H_{,\tau}+2H^2).
\end{align}
The curvature $R$ has the dimensions of $H^2$ and is not plotted as $R/H_0^2$. The quantities $q$ and $w_{\rm eff}$ are dimensionless, whereas $K$, $V$, $\rho$, and $p$ carry the corresponding energy-density dimensions in the adopted gravitational units. At a regular bounce $H=0$ with $H_{,\tau}>0$; thus $q$ and $w_{\rm eff}$ are undefined because they contain $H^{-2}$, even though $A$, $H_{,\tau}$, and $R$ can remain finite. The null energy condition is equivalent to $\rho+p=2K\geq0$.

Figures~\ref{fig:quintessence_plus}--\ref{fig:quintom_minus} show the six branches separately, with independent cosmic-time and vertical scales. The ordinate labeled $H$ is not normalized by a present-day value, and the ordinate labeled $R$ is not normalized by $H_0^2$; the scale-factor normalization $A(t_{\rm ref})=1$ does not alter $H$, $q$, or $R$. Consequently the illustrative curves must not be read as predictions for the present-day expansion history. The positive and negative power-law sectors yield identical metric observables for reflected initial data; only positive-power representatives are shown. The sampled cosmic-time durations range from approximately $0.160$ to $11.11$ in the chosen units; these are not physical lifetimes.

For a quantitative comparison, the kinetic eigenvalues and
the coefficients controlling the reduced dynamics are listed in
Table~\ref{tab:branch_invariants}. These values follow directly
from the canonical reduction, rather than from numerical
differentiation of the plotted curves. In particular, the
signature of $M$ is independent of the choice of initial data.
For the positive potential considered here, the background
equations give the exact diagnostic relations
\begin{equation}
\begin{split}
H_{,\tau}>0&\ \Longleftrightarrow\ K<0,\\
\frac{A_{,\tau\tau}}A>0&\ \Longleftrightarrow\ V>2K,\\
w_{\rm eff}<-1&\ \Longleftrightarrow\ K<0
\quad(H\ne0).
\end{split}
\label{eq:branch_diagnostics}
\end{equation}
The last equivalence assumes the Friedmann constraint
$K+V=6H^2>0$. A negative kinetic eigenvalue permits,
but does not force, $K<0$ along a given trajectory.

\begin{table}[ht]
\caption{Exact kinetic eigenvalues and reduced coefficients
for the representative choices $\lambda_1=2$,
$\lambda_2=4$, $m^{11},m^{22}=\pm1$, and $s=+1$.
Displayed decimals are rounded; $Q_i$ and $B$ are
defined in the canonical reduction. The values of $p_3^2$ use $r_1=1$, $r_2=2$ and the admissible solution types in Table~\ref{scheme}.}
\label{tab:branch_invariants}
\begin{tabular}{lrrrrrr}\hline
Branch & $\kappa_{\rm low}$ & $\kappa_{\rm high}$ &
$Q_1$ & $Q_2$ & $B$ & $p_3^2$\\\hline
Quintessence $+$ & $-2$ & $4$ & $42$ & $60$ & $-16.457$ & $0.005498$\\
Quintessence $-$ & $2/3$ & $4/3$ & $-18$ & $-180$ & $115.200$ & $0.000675$\\
Phantom $+$ & $-4$ & $2$ & $30$ & $12$ & $-115.200$ & $0.003183$\\
Phantom $-$ & $-4/3$ & $-2/3$ & $90$ & $252$ & $16.457$ & $0.001640$\\
Quintom $+$ & $-2.431$ & $2.431$ & $27.875$ & $68.502$ & $-29.413$ & $0.003205$\\
Quintom $-$ & $-1.097$ & $1.097$ & $-3.875$ & $195.498$ & $363.865$ & $0.000653$\\\hline
\end{tabular}
\end{table}

The transition points can be identified directly from the exact
solutions, without numerical differentiation of the plotted curves.
For $H\neq0$, the conditions $q=0$, $q=-1$, and $R=0$
correspond, respectively, to $V=2K$, $K=0$, and $q=1$.
These criteria provide a coordinate-independent physical
interpretation of the acceleration intervals, phantom-divide
crossings, and changes of sign of the Ricci scalar. Their
locations in the auxiliary coordinate $t$ depend on the
illustrative integration constants and on the chosen time
orientation; we therefore do not assign observational
significance to numerical transition times. In the phantom
$m_-$ branch, the bounce is instead determined by $H=0$,
with $A>0$ and $H_{,\tau}>0$. Although $q$ and
$w_{\rm eff}$ are undefined at this point, this does not
imply a curvature singularity.

The panels can be interpreted jointly: $A_{,\tau\tau}/A=(V-2K)/6$, so acceleration is controlled by the relative kinetic and potential contributions, while the sign of $K$ determines the evolution of $H$. At $H\ne0$, a sign change of $K$ corresponds to a crossing of $w_{\rm eff}=-1$. The logarithmic fields determine the potential contributions through their exponentials, whereas the mixed kinetic term prevents assigning the total kinetic energy to either field separately.

\paragraph{Quintessence, $m_+$.} Figure~\ref{fig:quintessence_plus} shows an expanding universe evolving from deceleration to acceleration. Initially $2K>V$; subsequently potential domination permits acceleration. The indefinite kinetic matrix allows $K$ to become temporarily negative, producing an interval of increasing $H$ and $w_{\rm eff}<-1$ (minimum $q\simeq-1.026$). The kinetic contribution then becomes positive again, while expansion remains accelerated at the final plotted point. The Ricci scalar changes from negative to positive within the sampled interval, reflecting the change in the expansion dynamics rather than a singularity.

\paragraph{Quintessence, $m_-$.} In Fig.~\ref{fig:quintessence_minus}, the positive-definite kinetic matrix ensures $K\ge0$ and a monotonically decreasing $H$. The evolution contains a transient accelerated phase ($q_{\rm min}\simeq-0.287$), bounded by decelerated expansion on both sides. During acceleration $V>2K$, but the null energy condition remains satisfied. The subsequent recovery of kinetic dominance relative to the potential explains the return to deceleration without a phantom crossing.

\paragraph{Phantom, $m_+$.} Figure~\ref{fig:phantom_plus} exhibits expansion throughout the plotted interval. The large initial energy density corresponds to a large $H$ and curvature. Both decrease substantially between the plotted endpoints. An intermediate interval with $V>2K$ produces acceleration, and the temporary negative kinetic contribution yields superacceleration ($q_{\rm min}\simeq-1.330$). As $K$ becomes positive and $2K>V$ again, the solution returns to decelerated expansion. The phantom designation of the diagonal kinetic coefficients does not imply a permanently phantom effective equation of state.

\paragraph{Phantom, $m_-$.} Figure~\ref{fig:phantom_minus} displays contraction followed by expansion, with a nonzero minimum of $A$. The negative-definite kinetic matrix gives $H_{,\tau}>0$ for nonzero field velocities, enabling $H$ to cross zero. At the bounce, $K=-V$, $\rho=0$ and $p=-2V<0$; the acceleration and Ricci scalar remain finite and positive. The divergence of $q$ and $w_{\rm eff}$ arises from their normalization by $H^2$, not from a curvature singularity at the bounce. The expanding phase is superaccelerated throughout the sampled interval. Local regularity does not establish global nonsingularity or perturbative stability.

\paragraph{Quintom, $m_+$.} In Fig.~\ref{fig:quintom_plus}, an initially decelerated expansion enters a transient accelerated regime and subsequently returns to deceleration. The kinetic contribution changes sign twice, allowing the effective equation of state to cross the phantom divide in both directions ($q_{\rm min}\simeq-1.091$). The Ricci scalar remains positive over the plotted interval. This behavior illustrates the competition between the mixed kinetic contribution and the potential rather than permanent phantom domination.

\paragraph{Quintom, $m_-$.} Figure~\ref{fig:quintom_minus} exhibits two accelerated intervals separated by decelerated expansion. The initial and final plotted states have $K<0$ and increasing $H$, whereas the intermediate positive kinetic contribution permits $H$ to decrease and the expansion to decelerate. The effective equation of state crosses the phantom divide twice, and the Ricci scalar changes sign twice. The two accelerated phases therefore have a different origin from the single transient acceleration of the positive-definite quintessence branch. No late-time attractor is inferred from these finite intervals.

For the six configurations in Table~\ref{scheme}, only the negative-root quintessence sector has a positive-definite kinetic matrix. The other five contain at least one negative kinetic eigenvalue, indicating ghost degrees of freedom in the scalar-field formulation \cite{Gross2021}. The existence of a regular background bounce does not establish stability against perturbations \cite{BattefeldPeter2015,BrandenbergerPeter2017}.
}

\paragraph{Local properties of the phantom bounce.}
The background equations imply $6H^2=K+V$ and
$H_{,\tau}=-K/2$. At a regular bounce $\tau_b$, with
$H_b=0$ and $V_b>0$, one therefore has
\begin{equation}
K_b=-V_b,\qquad H_{,\tau b}=\frac{V_b}{2}>0.
\end{equation}
For smooth finite scalar data, the local expansion is
\begin{equation}
A(\tau)=A_b\left[1+\frac{V_b}{4}(\tau-\tau_b)^2
+O\bigl((\tau-\tau_b)^3\bigr)\right].
\end{equation}
Consequently, the bounce is a strict local minimum of the
scale factor, with finite $R_b=3V_b$ and
$(\rho+p)_b=-2V_b<0$. If the initial data are varied
smoothly while preserving the Friedmann constraint, the
nonzero slope $H_{,\tau b}$ ensures, by the implicit-function
theorem, that a nearby regular bounce persists. This is
a statement about the local background evolution, not
perturbative stability or geodesic completeness. In
particular, the singularities at the boundaries of the
illustrated phantom branch remain.

\paragraph{Asymptotic behavior and physical properties.}
For the nonzero-energy families, write $A=A_*e^{k(t-t_*)}\prod_i|F_i|^{\alpha_i}$, absorbing constant factors into $A_*$. If $u_j=(T_s^{-1})_{1j}$ (with indices $j=1,2,3$), then $k=2u_3Bp_3$ and $\alpha_i=2u_i+u_3D_i/Q_i$. Near a zero at $t_s$, let $\gamma$ be the sum of the exponents of the vanishing factors. For $\gamma\ne0$, $A\sim C|t-t_s|^\gamma$ and
\begin{equation}
q\to2+1/\gamma,\qquad w_{\rm eff}\to1+2/(3\gamma).
\end{equation}
The cosmic-time integral converges at this endpoint if $\gamma>-1/3$. For $\gamma>0$ the scale factor vanishes and $H^2$ diverges; for $-1/3<\gamma<0$ both the scale factor and $H^2$ diverge. For $\gamma<-1/3$, $A$ diverges only at infinite cosmic time and $H\to0$. At $\gamma=-1/3$ the cosmic time diverges logarithmically and $H$ tends to a nonzero constant in magnitude. These are background limits, not statements about geodesic completeness. More explicitly, for $x=|t-t_s|$ and $\gamma\ne-1/3$,
\begin{equation}
|\tau-\tau_s|\sim
\frac{24C^3}{|3\gamma+1|}x^{3\gamma+1},
\qquad
|H|\sim\frac{|\gamma|}{24C^3}x^{-3\gamma-1}.
\label{eq:proper_endpoint_scaling}
\end{equation}
When $\gamma>-1/3$ the proper-time endpoint is finite,
and the leading behavior is
$A\propto|\tau-\tau_s|^{\gamma/(3\gamma+1)}$.
For $\gamma<-1/3$ the endpoint is at infinite proper time,
with $A\propto|\tau|^{\gamma/(3\gamma+1)}$.
At $\gamma=-1/3$, $|\tau|\propto|\ln x|$ and
$|H|$ approaches a constant. These statements assume a
nonzero leading exponent and do not cover cancellations
that require the next term in the expansion.

For hyperbolic factors at $t\to\pm\infty$, $A\sim C_\pm e^{\kappa_\pm t}$ with $\kappa_\pm=k\pm\sum_i\alpha_i r_i$. If $\kappa_\pm\ne0$, then $q\to2$ and $w_{\rm eff}\to1$. The scale factor vanishes at finite cosmic time if the exponential decays, and grows without bound at infinite cosmic time otherwise.

\begin{table*}[t]
\caption{Endpoint behavior for the illustrated parameters and reversed time orientation. The domains refer to the original coordinate $t$. At infinite-proper-time expanding limits, $H\to0$ for the representatives shown.}\label{tab:endpoints}
\small
\begin{tabular}{llll}\hline
Sector and root & Domain & Past endpoint & Future endpoint\\\hline
Quintessence $+$ & $(0,\infty)$ & Finite-time $A\to0$ & Accelerated expansion ($H\to0$)\\
Quintessence $-$ & $\mathbb R$ & Finite-time $A\to0$ & Decelerated expansion ($H\to0$)\\
Phantom $+$ & $(0,\infty)$ & Finite-time $A\to0$ & Decelerated expansion ($H\to0$)\\
Phantom $-$ & $(0,\pi/2)$ & Finite-time divergent $A$ & Big Rip\\
Quintom $+$ & $(0,\infty)$ & Finite-time $A\to0$ & Decelerated expansion ($H\to0$)\\
Quintom $-$ & $(0,\infty)$ & Finite-time $A\to0$ & Big Rip\\\hline
\end{tabular}
\end{table*}
Table~\ref{tab:endpoints} summarizes the endpoints of the connected
domains containing the plotted intervals. The classification follows from
the exact exponents, not from extrapolating the numerical figures.
In particular, the time orientation used for the figures is opposite
to increasing auxiliary $t$. For the quintessence $+$ branch,
$\gamma=-17/35$ at $t\to0^+$, so the corresponding future lies at
infinite proper time, with $A\to\infty$, $H\to0$, and
$q\to-1/17$. This is accelerated power-law expansion, not a
de Sitter attractor. For the quintessence $-$ branch, the
future corresponds to $t\to-\infty$; its nonzero
exponential rate gives $q\to2$ and hence deceleration.
The phantom $+$ and quintom $+$ branches likewise have
$q\to9/7$ and $q\to 2+1/\gamma>0$, respectively, at
their future $t\to0^+$ limits, where $\gamma=-7/5$ and
$\gamma\simeq-0.60568$. In the quintom $-$ branch,
$\gamma\simeq-0.06138$ at $t\to0^+$; thus the future
endpoint is a finite-proper-time Big Rip. In all cases
the endpoint names describe the particular time-oriented
representatives, not every possible initial-data choice. In the trigonometric branch the exponent at $t=0$ is $-19/105$, whereas at $t=\pi/2$ it is $-1/21$. Both endpoints are at finite cosmic time, with divergent scale factor and curvature. Indeed, their proper-time power-law exponents are
$(-19/105)/(1-57/105)=-19/48$ and
$(-1/21)/(1-1/7)=-1/18$, respectively.
Thus the scale factor diverges at both ends at finite
proper time. The corresponding leading behavior
$|H|\propto|\tau-\tau_s|^{-1}$ distinguishes these
curvature-singular boundaries from the regular interior
bounce. The names ``past'' and ``future'' in the table
refer to the reversed time orientation adopted for the
illustrations, not to the sign of the original coordinate
$t$. Thus the regular interior bounce does not remove the endpoint singularities. None of the illustrated solutions approaches de Sitter at its domain endpoints. These conclusions are parameter dependent.

For positive potentials, the null, weak and dominant energy conditions are equivalent to $K\ge0$ on the constraint surface, whereas the strong energy condition additionally requires $2K\ge V$. At a regular bounce $H=0$ and $H_{,\tau}>0$, so $K=-V<0$ and the null energy condition is violated. The Ricci scalar there is $R=3V$, finite for finite $V$. The positive-definite branch satisfies the null energy condition everywhere, including its accelerated intervals; the indefinite branches require evaluation along each solution.


\section{Final remarks}\label{conclusions}
In this work, we have obtained exact classical solutions for a spatially flat FRW cosmological model with two scalar fields, mixed kinetic coupling, and power-law potentials. The Hamiltonian formalism and the corresponding canonical transformations provide a unified description of the different solution families. Their admissibility conditions and kinetic signatures have been explicitly established.

The equivalence between positive and negative potential powers follows from a simultaneous reflection of the logarithmic scalar fields. For correspondingly transformed initial data, the two parametrizations yield identical background cosmological observables.

The representative solutions exhibit different regimes of accelerated and decelerated expansion. Their asymptotic analysis reveals distinct cosmological behaviors, including finite-time singularities and expansion over infinite cosmic time. In particular, the negative-definite kinetic configuration admits a regular background bounce, although singularities occur at both boundaries of the illustrated domain.

The presence of negative kinetic eigenvalues in several branches limits their interpretation as physically viable cosmological models. The results presented here concern exact classical background solutions; their perturbative stability and observational viability remain open questions.
\newpage
\acknowledgments{ \noindent This work was partially supported by
PROMEP under grant UGTO-CA-3. J.S. was partially supported by SNI-CONACYT.
A.G.O. (CVU 552250) and J.L.P. (CVU 218255)  acknowledges support from SECIHTI through a postdoctoral fellowship.}

\section*{Conflict of interest}

The authors declare that they have no competing interests.

\section*{Data availability}

No external datasets were used in this study. The numerical
results supporting the findings of this work can be reproduced
from the analytical expressions presented in the manuscript.

\section*{Code availability}

The numerical code used to generate the figures is available
from the corresponding author upon reasonable request.

\section*{Author contributions}

J.S. and J.L.P contributed to the conceptualization, Hamiltonian formulation,
and derivation of the exact analytical solutions. A.G.O. contributed
to the analytical verification, numerical implementation, and physical
interpretation of the cosmological solutions. All authors contributed
to the preparation and revision of the manuscript.

\end{document}